\documentclass[12pt]{spieman}  
\usepackage{amsmath,amsfonts,amssymb}
\usepackage{graphicx}
\usepackage{setspace}
\usepackage{tocloft}
\usepackage{lineno}
\usepackage{bm}
\usepackage{color,soul}

\newcommand{\marknew}[1]{#1}

\soulregister{\cite}{7}
\soulregister{\citenum}{7}
\soulregister{\it}{7}
\soulregister{\ref}{7}
\soulregister{\pageref}{7}

\title{Demonstration of a photonic circuit wavefront sensor}

\author[a]{Jonathan Lin}
\author[b]{Rachel Morgan}
\author[a]{Ruslan Belikov}
\author[b]{Eduardo Bendek}
\author[a]{Kevin Fogarty}
\author[a]{Kevin Sims}
\author[a]{Dan Sirbu}

\affil[a]{NASA Ames Research Center, Moffett Field, CA 94035, USA}
\affil[b]{SETI Institute, 339 Bernardo Ave, Mountain View, CA 94043}

\cftpagenumbersoff{figure}
\cftpagenumbersoff{table} 
\begin{document} 
\maketitle

\begin{abstract}
The next generation of high-contrast imagers will require precise correction of quasistatic wavefront aberrations to achieve a contrast deep enough to reveal Earth-like exoplanets. We demonstrate that a mesh of photonic Mach-Zehnder interferometers can implement an optical transformation which achieves near-maximal sensitivity to phase aberrations. This demonstration was performed using AstroPIC, a photonic integrated circuit being developed at NASA Ames Research Center. The AstroPIC Gen 1 contains 9 single-mode waveguide channels, each of which receives light from a pupil-plane subaperture. Once guided, the 9 channels are repeatedly interfered using 36 Mach-Zehnder interferometers in a pyramid arrangement. This device can in principle apply any $9 \times 9$ unitary operation, including that of a maximally sensitive wavefront sensor. We operate AstroPIC to a such a state and find an average sensitivity of $\approx 1.70$ to subaperture piston modes. We also demonstrate open-loop linear phase retrieval.
\end{abstract}


{\noindent \footnotesize\textbf{*}Jonathan Lin,  \linkable{jonathan.w.lin@nasa.gov} }

\begin{spacing}{1}   

\section{Introduction}
\label{sect:intro}  

NASA's planned Habitable Worlds Observatory aims to directly image Earth-like exoplanets, an undertaking which imposes strict requirements on both coronagraphic contrast --- around $10^{-10}$ in the visible, within an angular separation of 100 mas --- and wavefront stability, at the level of \marknew{$\sim 10 $ pm/hr \cite{hwotech}}. The latter drives the need for wavefront sensors (WFSs) which can precisely measure extremely small amounts of instrument-driven quasistatic wavefront aberration, enabling their correction and thereby recovering deep contrast. In such applications, WFS performance is often quantified by the ``sensitivity'', which measures how strongly the intensity image of a WFS changes as a function of aberration amplitude. The specific version of the sensitivity metric assumed throughout this work can be derived through an information theory framework\cite{Trzaska:25} or via noise propagation\cite{Chamb:23,Chamb:24}; Equation 2 of Ref. \citenum{Lin:26} gives a formula, which is repeated here. The total sensitivity of a WFS which applies unitary transformation $U$, with respect to a phase aberration mode $\boldsymbol{\phi}_k$, can be written as
\begin{equation}\label{eq:sens}
    \mathcal{S}(U,\boldsymbol{\phi}_k) = \sqrt{\sum_j S_j^2(U,\boldsymbol{\phi}_k)}.
\end{equation}
where $S_j$ is the ``single-channel sensitivity":
\begin{equation}
    S_j(U,\boldsymbol{\phi}_k) = \Bigg|\dfrac{\partial I_j}{\partial a_k}\Big|_{\bm{a}=0}  \Bigg|/\sqrt{I_j}.
\end{equation}
Here $I_j$ is the $j$th intensity output of the WFS and $a_k$ is the mode amplitude in phase aberration mode $k$. Defined this way, the sensitivity $\mathcal{S}$ carries several interpretations: it is (the square root of) the Fisher information, a measure of fringe contrast, and the reciprocal of the phase retrieval uncertainty with a single-photon measurement. It can be shown that $0\leq \mathcal{S} \leq 2$ \cite{pat}. Beyond sensitivity, common-path architectures where the WFS and science instrument share the same beamline are also desirable to mitigate non-common-path aberrations\cite{Martinez:12:NCPA1}, one of the main sources of degradation in coronagraphic contrast.

Several WFSs which achieve high sensitivity have been demonstrated or proposed: examples include the unmodulated pyramid WFS\cite{Agapito:23}, the Zernike WFS\cite{Fauvarque:16,chamb:21}, the photonic lantern WFS\cite{Norris:20,Lin:25,aditya}, and the piston-adapted WFS \cite{Trzaska:25,Trzaska:26}. Of these approaches, only the last achieves maximum sensitivity for all phase aberration modes, although variants of the Zernike WFS employing phase-induced amplitude apodization\cite{Haffert:23,Taras:26} can come close. Furthermore, only the photonic lantern WFS is typically common-path with science, assuming that the science instrument is also lantern-fed (e.g. high-resolution spectroscopy), though some Zernike WFS concepts which combine the coronagraphic and Zernike phase masks can be common-path with coronagraphic imaging.\cite{patel}

This work considers another type of WFS, which relies on two main principles. The first is that a two-beam Mach-Zehnder interferometer (Figure \ref{fig:mzi}) \marknew{has full control over the intensities of its outputs, assuming total energy is preserved. Equivalently, the interferometer can apply any $2\times 2$ unitary transformation up to an output phase. The second is that larger unitary matrices can be decomposed into a product of such transformations. As such, a system of sufficiently many MZIs can implement any power-preserving optical operation that takes a complex wavefront to an intensity,} including that of a maximally sensitive wavefront sensor. The AstroPIC project at NASA Ames Research Center implements such a system on a photonic integrated circuit (PIC) to leverage lithographic fabrication, enabling large systems of interferometers which would be \marknew{impractical to realize with bulk optics}: AstroPIC Gen 1 contains 36 MZIs, each with two active phase shifters, on a chip around 1 cm long. Besides the advantages in optomechanical stability, such a device is fully active, meaning that wavefront sensing is just a single electronic state of the device, along with optimal coronagraphy\cite{guyoncoro,rus}, imaging, and operations in between. As a corollary, PIC-based coronagraphs and WFSs can share the same photonic hardware, and are therefore common-path, \marknew{at least with respect to the upstream bulk optics: for instance, a circuit may chop between its coronagraph and WFS modes, or a coronagraphic circuit could be augmented with a dedicated WFS circuit operating solely on rejected starlight.}

To show that AstroPIC can be programmed as a highly sensitive wavefront sensor, we operate the chip to implement a WFS operation, measure the intensity response as a function of phase aberration, and perform linear phase retrieval. The specific unitary transformation applied, which is derived in Ref. \citenum{Lin:26}, achieves $\mathcal{S}=2$ for phase aberrations orthogonalized against piston; we experimentally verify that our system comes close to this limit. \S\ref{sec:astropic} gives an overview of the AstroPIC testbed, while \S\ref{sec:method}-\ref{sec:results} presents the method and results of the WFS demonstration. In \S\ref{sec:disc}, we discuss current limitations and future prospects for PIC-based WFSing.

\section{Overview of AstroPIC}\label{sec:astropic}

\begin{figure}
    \centering
    \includegraphics[width=\linewidth]{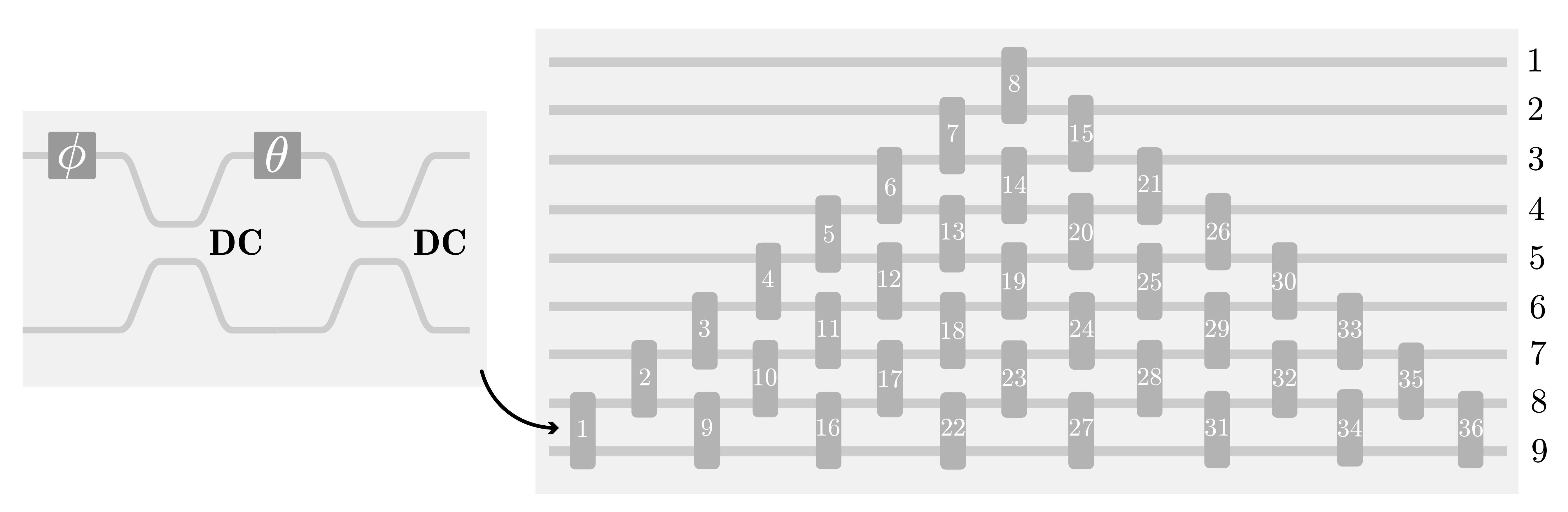}
    \caption{Left: design of the photonic 2-beam Mach-Zehnder interferometers (MZIs) used on the AstroPIC chip. Each MZI has two phase shifters, designated $\phi$ and $\theta$, respectively, and two directional couplers (labeled ``DC'' in black). Each DC acts like a 50:50 beamsplitter. Right: MZI arrangement on AstroPIC chip. Each labeled box represents an MZI. The numbering on the right edge of the chip is the channel indexing. }
    \label{fig:mzi}
\end{figure}

\begin{figure}
    \centering
    \includegraphics[width=\linewidth]{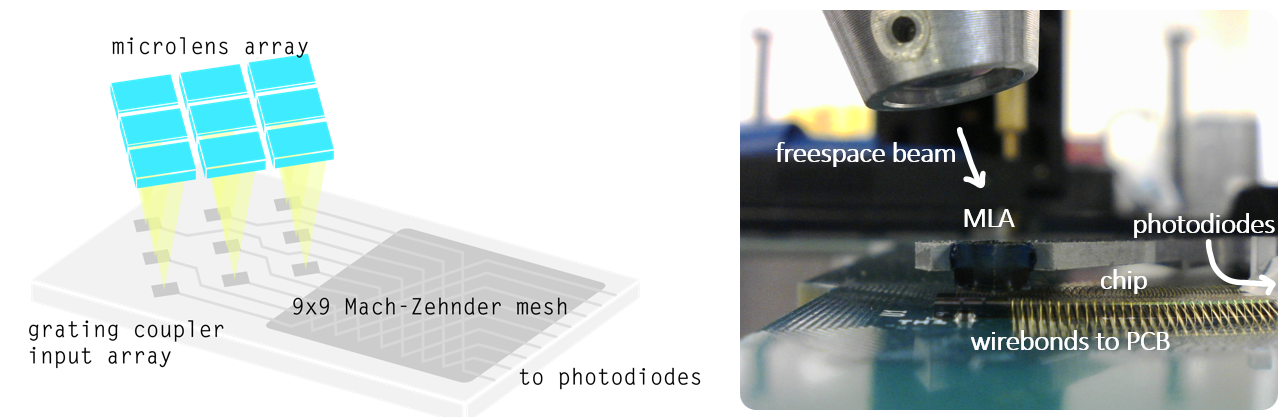}
    \caption{Overview of the AstroPIC chip. Left: a diagram of the chip and injection setup. The pupil-plane wavefront is focused using a microlens array into 9 on-chip grating couplers, which guide the light into 9 single-moded waveguides. The 9 beams are then interfered using a system of 36 Mach-Zehnder interferometers. Each crossing of lines denotes an interferometer. Right: a side view of the chip and injection setup. Shown are the microlens array (MLA) and printed circuit board (PCB) which connects the phaseshifters to the control electronics (not shown). }
    \label{fig:overview}
\end{figure}

The Gen 1 AstroPIC chip \cite{sirbu1,sirbu2,rm} is a 9-input, 9-output silicon-on-insulator photonic chip containing 36 MZIs arranged in a full triangular arrangement (i.e. a Reck architecture), fabricated using electron beam lithography by Applied Nanotools. Each MZI contains two directional couplers, acting as beamsplitters, and two thermo-optic phase shifters; Figure \ref{fig:mzi} gives an overview of the MZI design and overall arrangement. The 72 phase shifters are controlled using two National Instruments PXIe 6379 Data Acquisition units, which have a 16-bit resolution; we achieve $\gtrsim 2\pi$ phase shift with a heater voltage of 6 V at 1550 nm. From simulation, we estimate a split ratio for AstroPIC's directional couplers at this wavelength of $\approx 44\%:56\%$. This splitter imbalance is one of the primary limitations in improving our WFS demonstration, as will be discussed later.

As shown in Figure \ref{fig:overview}, AstroPIC is \marknew{coupled in free space via a microlens array}. The testbed source is an Optilab TWL-C-B monochromatic laser set to 1550 nm and a nominal power of $16$ dBm $\approx 40$ mW, though much of this is lost in pupil reimaging optics, which collimate the laser light, stop the beam down to 3 mm, and then compress the beam down to 300 $\mu$m. The beam then lands on the microlens array, which produces a $3\times 3$ grid of focal spots at 100 $\mu$m pitch. This light is coupled into AstroPIC using 9 on-chip grating couplers. The coupling efficiency of the current grating coupler design is $\approx 30\%$; an updated design on the next-generation chip should have over double this efficiency \cite{Valdez:24}. Once the light passes through the MZI mesh, the light is coupled into single-mode fibers using another set of grating couplers. Finally, the intensities of the 9 output fibers are read out using fiber-coupled photodiodes (Thorlabs DET01CFC). The end-to-end throughput, as measured immediately before the input grating couplers and immediately after the output single-mode fibers, is on the order of a few percent, though it is important to emphasize that AstroPIC Gen 1 was not designed for throughput, and that future iterations will of AstroPIC will have throughput improvements. \marknew{Future chip designs can also be adapted to match arbitrary telescope apertures, by placing gratings only where there will be light.}

\section{Methodology}\label{sec:method}
The process to operate AstroPIC as a maximally sensitive WFS can broadly be divided into four parts. First is the derivation of the matrix operation corresponding to a maximally sensitive WFS, which was done in Ref. \citenum{Lin:26}. The second step decomposes this matrix into a product of simpler component matrices, each corresponding to the action of a two-beam MZI, and extracts from each component matrix the required $\phi$ and $\theta$ phase shifts for every MZI. We use a method known as Reck decomposition, first given in Ref. \citenum{reck}; however, the original form of this decomposition gives the matrices in an order that do not match the physical layout of the AstroPIC chip, and so we used a more general version of the decomposition given in Ref. \citenum{Clements:16}, with a modification to partially account for unbalanced directional couplers. This method is summarized in \S\ref{ap:decomp}. The third step involves calibrating the thermo-optic phase shifters to find the heater voltages which produce the required phase shifts, and is summarized in \S\ref{ap:cal}. We verified our process for steps 2 \& 3 by photonically implementing a 2D discrete Fourier transform, i.e. a lens, and testing the imaging behavior under point source translation. Finally, after the voltages corresponding to the WFS state are written to the chip's phase shifters, we test it by injecting known phase aberrations into the system. We elaborate on this process next.

Because the AstroPIC testbed does not currently contain an externally controllable source of wavefront error like a deformable mirror (DM), we rely on the $\phi$ phase shifters of the first diagonal of MZIs (numbered 1-8 in Figure \ref{fig:mzi}) to inject phase aberrations. This front line of phase shifters can be thought of as a photonic DM, whose actuator modes normalized to unit RMS amplitude in radians are of the form $[0,\dots,\sqrt{N},\dots,0]^T$; $N$ is the number of channels. We call these modes the subaperture piston modes (or ``poke'' modes) to distinguish them from the global piston mode $[1,\dots]^T$ which covers the whole aperture. AstroPIC has access to 8 such modes; referring to Figure \ref{fig:mzi}, there is no $\phi$ phase shifter for channel 9, and so we take the phases of the other beamlines as relative to channel 9. The subaperture piston aberrations are injected into the system by adding to the phase shift of the first line of $\phi$ phase shifters. Though we do not operate in closed-loop, this process is similar to closed-loop demonstrations of WFSs where phase aberrations are injected and corrected by the same DM.

After actuating AstroPIC's phase shifters to the WFS state, we use the above method to measure intensity response curves for each of the 8 subaperture piston modes as well as the sensitivity. Similar sensitivity will be obtained for any other normalized basis of phase aberrations constructed from a linear combination of the subaperture piston modes and orthogonalized against the global piston mode. For a sufficiently large number of channels, any phase aberration basis of interest can be constructed in this way, but if the number of channels is limited, then pupil-plane coupling with a microlens array is unoptimal, and it would be better to couple light via a mode sorter which accepts light in the global piston mode and the dominant aberration modes of the system. Lastly, we measure a response matrix, perform a pseudoinverse, and use the resulting control matrix for open-loop linear phase retrieval. Both results are presented in the next section.

\section{Results}\label{sec:results}
\begin{figure}
    \centering
    \includegraphics[width=\linewidth]{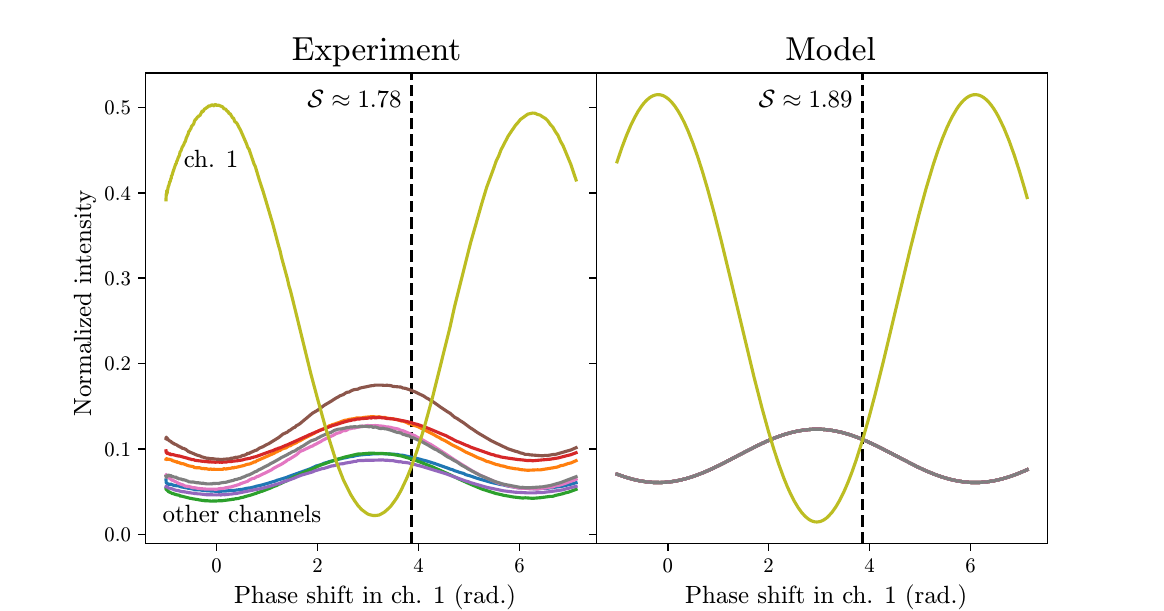}
    \caption{WFS experiment using AstroPIC. The chip is actuated to a WFS state, and the $\phi$ phase shifter at the top of the mesh is modulated to emulate a subaperture piston aberration of varying amplitude. The phase shift is measured relative to the bottom channel (\#9). Left: the experimentally measured output intensities of the chip as a function of phase shift. Right: the expected output intensities, as computed by an analytic, idealized PIC model assuming balanced directional couplers and perfect phase shifter calibration.}
    \label{fig:wfsint}
\end{figure}

Figure \ref{fig:wfsint} shows the 9 output intensities of the chip in the WFS state as a function of the phase shift in subaperture 1 (corresponding to channel 1 in Figure \ref{fig:mzi} and the top lenslet in Figure \ref{fig:overview}), along with the prediction from an idealized, analytic model. \marknew{The model intensities are computed by passing a flat electric field through the ideal $9\times 9$ WFS matrix, and implicitly assume perfect phase shifter calibration and perfect 50:50 directional couplers. The model intensities are additionally shifted to account for the fact that we reuse some phase shifters to inject the piston aberrations, which offsets our intensity curves.} The phase shift measured by the horizontal axis is relative to channel 9, and the maximum phase shift corresponds to the maximum heater voltage, 6 V. The vertical line marks the phase shift required to apply the WFS matrix, about which we measure a sensitivity of $\mathcal{S}\approx 1.78$. 

This is somewhat closer to the theoretical limit than one might expect, since the injected aberration modes are not orthogonal to the global piston mode. For subaperture piston aberrations, it can be shown that the maximum sensitivity is reduced to $2\times \sqrt{(N-1)/N} \approx 1.89$ for $N=9$, which we have also verified numerically. \marknew{All sensitivity measurements are summarized in Table \ref{tab:data}. The average sensitivity for all subaperture piston modes is $\approx 1.70$, slightly lower than what was quoted in Ref. \citenum{Lin:proc}, which originally presented these results but made a minor calculation error. We also note that the sensitivity for mode 3 exceeds the theoretical limit by $\approx$ 5\%. Since our sensitivity calculation produces the expected values for the analytic model, we believe this to instead be an effect of calibration error, particularly in the phase shifters used to inject aberrations. As discussed in \S\ref{ap:cal}, these calibration errors are a residual effect of chip non-idealities such as the directional coupler imbalance and thermal crosstalk. Though we see no reason why such errors would be systematic, we note that such errors would skew our sensitivity measurements. Another potential culprit is a varying loss, either at the component or channel level, in which case normalization of the measurement data would improperly rescale the single-channel sensitivities. The layout of AstroPIC Gen 1 is such that losses due to waveguide bends in the directional couplers should be balanced regardless of the light path, but there may be a residual effect due to manufacturing variation or misalignment of the fiber array which couples light out of the chip. }

\begin{table}
\centering
\begin{tabular}{|c||c|c|c|c|c|c|c|c|c||c|} 
\hline
Mode \# & $S_1$ & $S_2$ & $S_3$ & $S_4$ & $S_5$ & $S_6$ & $S_7$ & $S_8$ & $S_9$ & $\mathcal{S}$\\
\hline
\hline
1 & 0.12 & 0.16 & 0.17 & 0.15 & 0.17 & 0.17 & 0.22 & 0.24 & 1.70 & 1.78\\
\hline
2 & 0.21 & 0.22 & 0.17 & 0.20 & 0.18 & 0.33 & 0.23 & 1.70 & 0.15 & 1.80 \\
\hline
3 & 0.20 & 0.27 & 0.26 & 0.24 & 0.27 & 0.24 & 1.87 & 0.26 & 0.20 & 1.99 \\
\hline
4 & 0.21 & 0.15 & 0.10 & 0.24 & 0.35 & 1.31 & 0.21 & 0.21 & 0.24 & 1.46 \\
\hline
5 & 0.06 & 0.10 & 0.08 & 0.09 & 1.48 & 0.21 & 0.29 & 0.17 & 0.29 & 1.57\\
\hline
6 & 0.11 & 0.17 & 0.41 & 1.33 & 0.13 & 0.20 & 0.20 & 0.07 & 0.19 & 1.46\\
\hline
7 & 0.19 & 0.25 & 1.80 & 0.05 & 0.31 & 0.22 & 0.16 & 0.34 & 0.12 & 1.91\\
\hline 
8 & 0.62 & 1.27 & 0.02 & 0.19 & 0.56 & 0.38 & 0.03 & 0.19 & 0.12 & 1.60 \\
\hline
\hline
Avg. &&&&&&&&&& 1.70\\
\hline
\end{tabular}
\caption{\marknew{Single-channel sensitivity $S_j$ and total sensitivity $\mathcal{S}$ for each subaperture piston mode. In each row, $\mathcal{S}$ is the quadrature sum of $S_j$; the average sensitivity across all modes is $\approx 1.70$.}}
\label{tab:data}
\end{table}

\begin{figure}
    \centering
    \includegraphics[width=\linewidth]{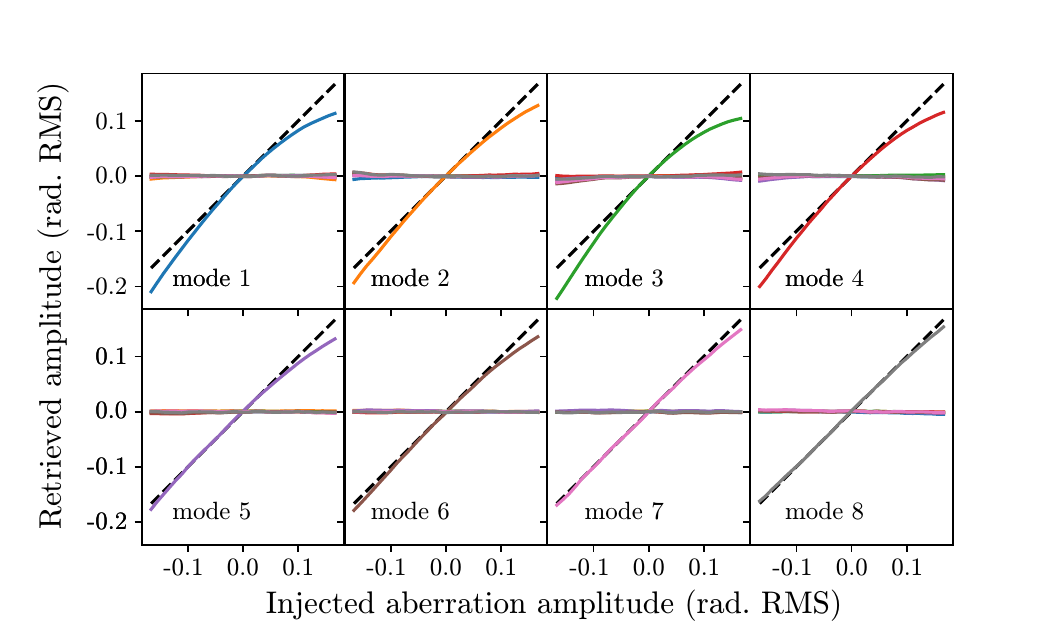}
    \caption{Phase retrieval plots for 8 subaperture piston modes. In all panels, the horizontal axis marks the amplitude of the injected aberration, while the vertical axis marks the estimated aberration amplitudes from linear phase retrieval. \marknew{All aberration modes are normalized to unit RMS amplitude.} In each panel, the solid-colored and roughly diagonally oriented trace corresponds to the injected aberration mode, while the other solid traces correspond to the other modes. The dashed black line marks $y=x$.}
    \label{fig:phaseret}
\end{figure}

With the chip in the same WFS state, we next applied small amounts of positive and negative aberration for each subaperture piston mode to measure the system's response matrix, and then pseudoinverted the matrix to perform linear phase retrieval.  The responses for only 8 subaperture piston modes need to be measured because one degree of freedom is lost to unitarity, which fixes the total power of the output channels; equivalently, the ninth subaperture piston mode can be formed from a linear combination of the other 8 modes and the global piston mode. Figure \ref{fig:phaseret} plots the retrieved RMS amplitude as a function of injected RMS amplitude for all 8 modes. If phase retrieval was perfect, the curve corresponding to the injected mode would follow $y=x$ (marked by the dashed black line), while all other modes would follow $y=0$. This is the case locally about the origin, but significant deviations begin to occur when the injected aberration amplitude exceeds $\gtrsim$ 0.1 rad RMS, or around 25 nm at $\lambda = 1550$ nm. \marknew{This nonlinearity-induced reconstruction error reaches $\lesssim$ 0.02 rad for 0.1 rad of injected error; this could be compensated for with nonlinear reconstruction methods \cite{Lin:24} including those based on neural networks \cite{Landman:20,tomeu}.} The small linear range of this sensor is expected given its high sensitivity.

\section{Discussion}\label{sec:disc}

Comparing the experimental results with the analytic model in Figure \ref{fig:wfsint}, we find only qualitative agreement. The observed deviations are unsurprising: high sensitivity to phase aberrations also implies high sensitivity to phase shifter calibration errors. In simulation, the scale of the observed deviations can be reproduced with phase shifter miscalibration on the order of 0.1 rad across the mesh. In the future, we hope to improve upon the calibration scheme outlined in \S\ref{ap:cal} and drive this error down further, perhaps by incorporating the thermal crosstalk\cite{xt} of AstroPIC's thermo-optic phase shifters. However, even with perfect calibration, there is still a fundamental limit in achievable accuracy with which AstroPIC can implement arbitrary optical transformations, driven by the directional couplers. A key result for a two-beam MZI is that deviation in the directional coupler split ratio from $50\%:50\%$ \marknew{limits the accessible unitary operations}, causing matrix decomposition methods such as Reck's to break down on non-redundant meshes\cite{Pai:2019} like AstroPIC. In our case, the imperfect split of the directional couplers limits how ``close'' AstroPIC can get to the desired matrix (exactly how close is left for future work). This limit is unrelated to the darkest achievable coronagraphic null depth: preliminary analytical and numerical calculations suggest that arbitrarily deep nulls are possible for reasonable values of directional coupler imbalance. 

\marknew{Whether or not a PIC-based WFS will be viable for a mission such as HWO will require continued technology development and a complete understanding of the wavefront error budget incurred by such a device. We defer a rigorous analysis for future work, but discuss some prospects now. The largest component of reconstruction error in our experiments is due to WFS nonlinearity, which will be driven down under closed-loop operation, and can also be mitigated with nonlinear reconstruction techniques \cite{Landman:20,tomeu,Lin:24}. We plan to test both in the near future. An estimate of the reconstruction error due photon noise is also important in determining the applicability to fainter targets. Maximally sensitive WFSs, as defined in this work, in theory already achieve the lowest measurement noise per photon\cite{Haffert:23}, but there is also more practical advantage: photonic WFSs typically concentrate light into fewer pixels than their bulk-optic counterparts. The spatial aliasing error is probably the most significant error term not yet formally considered, especially given the low spatial resolution of AstroPIC Gen 1. In the future, we will push spatial resolution: Gen 2 will have 16 resolution elements instead of Gen 1's 9, and lithographic fabrication easily scales further. In tandem, we can consider optical antialiasing, either via a focal stop or by coupling AstroPIC to the telescope using an optical mode sorter such as a photonic lantern.}

\marknew{In terms of technological readiness, spectral bandwidth remains the largest gap. Currently, the strongest spectral bandwidth limitation in AstroPIC Gen 1 comes from the grating coupler design, which accepts light at a 12$^\circ$ incidence angle; this induces a phase ramp which will smear white light fringes. This issue will be corrected on Gen 2, which uses a new grating coupler design that takes normal incidence and achieves a 1 dB bandwidth of $\approx 20$ nm \cite{Valdez:26}. If the 2D pupil can be reformatted into a 1D array, edge coupling\cite{Ai:25} offers even higher bandwidths. Still, pushing the operation of photonic circuits into broadband territory remains one of the biggest technical hurdles for wavefront sensing and coronagraphy, especially at the level baselined for HWO. With normal incidence couplers in place, one of the next dominant sources of bandwidth degradation will come from how well the individual channels of the photonic circuit are path-length-matched. In general, AstroPIC is designed to be matched in both path length and component loss; this involves, for instance, duplicating the directional coupler bends in every single channel whenever a directional coupler appears. However, manufacturing variation leaves residual path-length mismatch which requires compensation; this is what drives the need for phase shifter calibration (\S\ref{ap:cal}) in the first place. It remains to be seen with AstroPIC Gen 2 if the current calibration method will continue to work in narrowband light, and if the current phase shifter design has sufficient stroke. A third effect to consider is the chromaticity of the directional coupler split ratio, which impacts the fidelity of the matrix operation applied by the PIC as well as coronagraphic contrast limits. Some possible solutions include engineering more achromatic directional couplers\cite{harry} or using redundant MZI meshes\cite{Pai:2019}, which have more MZI than are needed in principle for univeral reprogrammability. For even broader bands, we may leverage the scalability of lithographic fabrication to spectrally multiplex the band onto multiple chips.}

Considering the high sensitivity and low dynamic range of the specific PIC WFS developed here, such a system will likely be most useful on space-based high-contrast imaging missions, where small amounts of wavefront aberration must be precisely controlled, or as a second-stage adaptive optics system for ground-based observation, correcting non-common-path aberrations and low-wind effect\cite{sauvage}. Compared to existing highly sensitive WFSs such as the photonic lantern and Zernike phase mask, PICs may have small advantages in the maximum achievable sensitivity, and in principle are completely common path with coronagraphy, assuming that the coronagraphy is also performed in a PIC. Besides that, one the most interesting advantages for the PIC architecture is its active nature: in the context of wavefront sensing, it should be possible to derive alternate PIC configurations which optimize for other WFS performance metrics such as dynamic range, or are sensitive to different aberration bases. If this is the case, a future PIC WFS should be able to perform trades similar to how a modulated pyramid WFS can trade sensitivity and dynamic range, but with a much greater degree of flexibility. 

In the near future, we hope to add an external DM to the AstroPIC testbed and perform a closed-loop demonstration with AstroPIC as the WFS, and to investigate alternate free-space-to-chip coupling methods such as photonic lantern injection. The latter may be desirable when the number of channels is limited, since the mode basis of a photonic lantern typically matches realistic phase aberrations better than the subaperture piston modes that come with microlens-based pupil-plane coupling. We also plan to perform similar experiments with AstroPIC Gen 2, which will have a $4\times 4$ input grating coupler array feeding a 16-channel full Reck mesh of 120 MZIs. Longer term, we hope to push broadband performance, potentially demonstrating AstroPIC as a polychromatic WFS as in Ref. \citenum{Lin:25}, and to bring AstroPIC on-sky. 

\section{Conclusion}\label{sec:conc}
We show that AstroPIC, a 9-input, 9-output silicon-on-insulator photonic chip with 36 active Mach-Zehnder interferometers arranged in a Reck mesh, can effect an optical transformation corresponding to a highly sensitive wavefront sensor. Because AstroPIC is coupled in the pupil-plane via a microlens array, the phase aberrations AstroPIC is sensitive to are the local piston aberrations across only one pupil-plane subaperture/lenslet. We recover an average sensitivity to these subaperture piston modes of $\approx 1.70$, near the fundamental upper limit of $\approx 1.89$ for this mode basis. We also measure a response matrix and demonstrate basic linear phase retrieval of the subaperture piston modes. Current challenges include the design of directional couplers, which must have a perfect $50\%:50\%$ splitting ratio, phase shifter calibration, and extension to broadband operation. In the future, active photonic integrated circuits could provide a shared platform for simultaneous coronagraphy and common-path wavefront sensing, both operating at their fundamental limits, in a compact, scalable, and optomechanically stable package.

\appendix

\section{Overview of matrix decomposition and partial correction for unbalanced directional couplers}\label{ap:decomp}
For reference, we first provide the propagation matrix for a two-beam MZI as shown in Figure \ref{fig:mzi}, with perfectly balanced beamsplitters:
\begin{equation}
A_{\rm MZI}= 
i e^{i\theta/2}
\begin{bmatrix}
e^{i\phi} \sin(\theta/2) & \cos(\theta/2)\\
e^{i\phi}\cos(\theta/2) & -\sin(\theta/2)
\end{bmatrix}.
\end{equation}

The matrix decomposition method assumed in this work (c.f. Refs. \citenum{reck,Clements:16}) is as follows. Given a unitary matrix $U$ of dimension $N$, we successively left-multiply its conjugate transpose $U^\dagger$ with simpler unitary matrices which are the decomposition components. Each component is the identity matrix with an $[i,j]\times [i,j]$ block replaced with $A_{\rm MZI}$, where $i$ and $j$ are the indices of the circuit channels being interfered.
The goal of each left multiplication is to successively zero an off-diagonal term of the overall matrix product, pending suitable choice of $\phi$ and $\theta$, and the decomposition is complete when the overall matrix product becomes diagonal. This takes $N(N-1)/2$ left multiplications. Because the matrix product remains unitary, the resulting diagonal matrix will have non-zero elements with modulus 1. This process ultimately yields the relation
\begin{equation}
    A_{N(N-1)/2}\dots A_2 A_1 U^\dagger = D
\end{equation}
where $A_j$ are the decomposition components and $D$ is the diagonal matrix. If necessary, both sides of the above can be left-multiplied by the conjugate $D^*$, corresponding to a final phase correction, giving
\begin{equation}
    D^* A_{N(N-1)/2} \dots A_2 A_1 = U.
\end{equation}
For intensity measurements, the output phase is not important and $D^*$ can be ignored.

The specific channels interfered at each step and the order in which terms are zeroed are related to the MZI mesh architecture; for AstroPIC's architecture, we perform operations in the MZI order shown in Figure \ref{fig:mzi}. Explicitly following the mesh structure, we first interfere channels 8 \& 9; the first decomposition component, $A_1$, is of the form
\begin{equation}
    A_1 = \begin{bmatrix}
        I  & 0\\
        0 & A_{\rm MZI,1}
    \end{bmatrix}
\end{equation}
where $I$ is the identity matrix and $A_{\rm MZI,1}$ is the $2\times 2$ propagation matrix for MZI 1. The angles $\phi_1$ and $\theta_1$ for MZI 1 are chosen such that the bottom-left term of $A_1 U^\dagger$ is zero. Next, we left multiply again by $A_2$, which interferes channels 7 \& 8:
\begin{equation}
    A_2 = \begin{bmatrix}
        I & 0 & 0 \\
        0 & A_{\rm MZI,2} & 0\\
        0 & 0 & 1
    \end{bmatrix}.
\end{equation}
The angles $\phi_2$ and $\theta_2$ are selected to zero the element in $A_2 A_1 U^\dagger$ immediately above the previous zeroed element. This process is repeated, ascending the column, until we reach the diagonal, at which point the process is repeated with the next column, and so on until we have performed $N(N-1)/2$ MZI operations. This order prevents subsequent zeroing operations from interfering with earlier ones.

Recalling that each matrix $A_j$ is selected to zero an off-diagonal element in $A_j \dots A_2 A_1 U^\dagger$, the required angles $\phi_j$ and $\theta_j$ for MZI $j$ are determined by solving the equation
\begin{equation}\label{eq:angle}
    a\, e^{i\phi_j}\cos(\theta_j/2) - b\,\sin(\theta_j/2) = 0,
\end{equation}
where the cosine and sine terms come from $A_j$ and the complex-valued matrix elements $a$ and $b$ come from $A_{j-1}\dots A_2 A_1 U^\dagger$. 

Now suppose that the directional couplers are systematically imbalanced by amount $d\gamma$, such that the split ratio of each is $0.5+d\gamma:0.5-d\gamma$. This imbalance could be due to broadband operation or manufacturing bias. The two-beam MZI propagation matrix is to first order in $d\gamma$ is
\begin{equation}
A_{\rm MZI}= 
i e^{i\theta/2}
\begin{bmatrix}
e^{i\phi} (\sin(\theta/2)-2 id\gamma\cos(\theta/2)) & \cos(\theta/2)\\
e^{i\phi}\cos(\theta/2) & -\sin(\theta/2) - 2 id\gamma \cos(\theta/2)
\end{bmatrix}.
\end{equation}
We partially account for the effect of splitter imbalance by modifying Eq. \ref{eq:angle} to use the above, giving
\begin{equation}
    a e^{i\phi_j}\cos(\theta_j/2) - b\left(\sin(\theta_j/2) +2id\gamma\cos(\theta_j/2) \right) = 0.
\end{equation}
This equation cannot always be solved, though the LHS can always be minimized. For the WFS experiments in this work, we solve for MZI angles using the above with $d\gamma = -0.06$, corresponding to the estimated $44\%:56\%$ split ratio of AstroPIC's directional couplers at 1550 nm. Note that this method is not optimal, but it is simple and yielded noticeable improvement.

\section{Phase shifter calibration procedure}\label{ap:cal}

In order to impart a specific shift on a given thermal phase shifter, we must first calibrate the voltage-to-phase relation for each phase shifter. Let $V$ be the heater voltage. For simplicity, we assume a second-order model in heater power, i.e. $V^2$:
\begin{equation}\label{eq:v2r}
    \omega \approx B \, V^2 + C \, V^4 + \omega_0.
\end{equation}
Here, $\omega$ is the phase shift and $\omega_0$ is the phase shift at 0 V, which is non-zero due to sidewall roughness of the waveguides. The scale of variation in $\omega_0$ for our thermal phase shifter design and fabrication method (electron beam lithography) is around 1 radian. Note that the above prescription ignores thermal crosstalk between phase shifters, which is left for future work.

Phase shifter calibration primarily involves measuring $\omega_0$, since the $B$ and $C$ coefficients are expected to be similar for every phase shifter, though in practice we treat $B$ and $C$ as phase-shifter-specific. There are two major challenges. First, the only observables are the 9 output intensities of the chip, which collectively receive the coupled effect of all 72 phase shifters, so that the calibration of one phase shifter may interfere with another. Second, $B$, $C$, and $\omega_0$ may be degenerate with other parameters unrelated to the phase shifters, including non-uniform input grating coupler illumination and small variations in the split ratios for the directional couplers. 

The first step of the calibration is to measure the global bar state of the chip. The bar state preserves the intensity of the beams -- it can be thought of as a ``no-mixing'' state, where light entering input $j$ of the chip exits output $j$ with the same intensity, though it may pick up a different phase compared to the other outputs. We performed this calibration using an alternate PIC injection, where only one grating coupler is illuminated at a time; full details are given in Ref. \citenum{rm}. Using the method in the reference, we obtained a global bar state with a measured intensity crosstalk on the order of $10^{-3}$, as well approximate values for $B$, $C$, and $\theta_0$ for all $\theta$ phase shifters, which are used to bootstrap the next part of the calibration. 

To calibrate the $\phi$ phase shifters, we opted to use the same free-space injection setup which is used for the WFS experiments in this work, where all grating couplers are simultaneously illuminated. This choice is motivated mostly by convenience, but also partially by necessity: a single-channel injection, like the one used to measure the global bar state, will not be able to calibrate the $\phi$ phase shifters in the first diagonal of MZIs (1-8 in Figure \ref{fig:mzi}; c.f. the supplement of Ref. \citenum{Harris:17}.) We use a simple method that is to first order robust against illumination unevenness in the pupil and directional coupler split ratio. For a single MZI, the method is developed as follows. Suppose the two directional couplers in the MZI have split ratios determined by $d\gamma_1$ and $d \gamma_2$, respectively. The propagation matrix for the first directional coupler is 
\begin{equation}
    A_{DC,1} = \begin{bmatrix}
        \sqrt{0.5+d\gamma_1} & i\sqrt{0.5-d\gamma_1} \\
        i\sqrt{0.5-d\gamma_1} & \sqrt{0.5+d\gamma_1} 
    \end{bmatrix}
\end{equation}
and similarly for the second coupler. Additionally, the $\phi$ phase shifter has the propagation matrix 
\begin{equation}
    A_{\phi} = \begin{bmatrix}
        e^{i\phi} & 0 \\
        0 & 1
    \end{bmatrix}
\end{equation}
where the phase shift $\phi$ can be approximated as $\phi \approx B V_\phi^2 + C V_\phi^4 + \phi_0$, with $V_\phi$ the voltage applied to the $\phi$ shifter and $\phi_0$ the 0 V bias; similar expressions hold for the $\theta$ phase shifter. Next, write the input electric field as the 2-element vector $\mathbf{u}\equiv [\sqrt{0.5+d\gamma_0},\sqrt{0.5-d\gamma_0}]^T$, where the parameter $d\gamma_0$ describes the unevenness in the input illumination of the MZI. To first order in $d\gamma_1$ and $d\gamma_2$, the measured intensity $\mathbf{s}$ is

\begin{equation}\label{eq:first}
\begin{split}
\mathbf{s} &= |A_{DC,2}A_\theta A_{DC,1}A_\phi \mathbf{u}|^2  \\
&\approx
\begin{bmatrix}
1/2 - d\gamma_0\cos(\theta) + \sqrt{1/4-d\gamma_0^2}\sin(\theta)\cos(\phi)\\
1/2 + d\gamma_0\cos(\theta) - \sqrt{1/4-d\gamma_0^2}\sin(\theta)\cos(\phi)\\
\end{bmatrix}\\
&+2d\gamma_1\sqrt{1/4-d\gamma_0^2}
\begin{bmatrix}
\sin(\phi)\cos(\theta) \\
- \sin(\phi)\cos(\theta)
\end{bmatrix}\\
&+2d\gamma_2\sqrt{1/4-d\gamma_0^2}
\begin{bmatrix}
\sin(\phi)\\
-\sin(\phi)
\end{bmatrix}.
\end{split} 
\end{equation}
Here, $|\mathbf{u}|$ is the elementwise modulus of $\mathbf{u}$, not the norm. 

To calibrate a $\phi$ phase shifter on a particular MZI, we first put the whole mesh into the global bar state, and then actuate the MZI's $\theta$ phase shifter to $\pm \pi/2$, sweeping the $\phi$ shifter over the full dynamic range for both $\theta$ settings, and record the output intensities. Denote $s(\phi,\theta)$ as the resulting intensity in the top output of the MZI. Taking the intensity difference between the two $\theta$ settings gives
\begin{equation}
    s(\theta=\pi/2)-s(\theta=-\pi/2) = 2\sqrt{1/4-d\gamma_0^2}\cos\phi.
\end{equation}
First-order terms in $d\gamma_1$ or $d\gamma_2$ are eliminated. Assuming the dynamic range of the $\phi$ phase shifter is enough for a full wave of variation, we may also rescale the range of the experimental data to $[-1,1]$, accounting for the $d\gamma_0$ dependence. The calibration proceeds by fitting data measured and normalized in this way to the functional form
\begin{equation}
    \cos(B V_\phi^2 + C V_\phi^4 + \phi_0').
\end{equation}
There is one additional correction: $\phi_0'$ does not correspond to an individual phase shifter. For a given MZI, $\phi_0'$ represents the phase difference between the two arms of the MZI immediately after that MZI's $\phi$ phase shifter, actuated to 0 V; this phase difference also includes the effect of any upstream $\phi$ phase shifters in other MZIs. Denote $\phi_{0,j}$ the true phase shift applied by the $\phi$ phase shifter in MZI $j$ at 0 V, and $\phi_{0,j}'$ as the measurement from the above calibration process. Below are some examples of how the two quantities are related.
\begin{equation}
\begin{split}
    \phi_{0,1}' &= \phi_{0,1} \\
    \phi_{0,2}' &= \phi_{0,2}-\phi_{0,1} \\
    \phi_{0,9}' &= \phi_{0,1}+\phi_{0,9} \\
    \phi_{0,10}' &= \phi_{0,2}+\phi_{0,10} - \phi_{0,1} - \phi_{0,9}.
\end{split}
\end{equation}
Similar relations can be made for every $\phi$ phase shifter, giving a linear system which is solved for $\phi_{0,j}$. These are the true 0 V phase shifter biases that should be plugged into \ref{eq:v2r} in place of $\omega_0$, completing the calibration of the $\phi$ phase shifters. 

The above calibration process can also be extended to refine the $\theta$ phase shifter calibration. Similar to before, we actuate the chip to the global bar state, and for a given MZI actuate $\phi \in \{0,\pi\}$, in both cases sweeping the $\theta$ shifter over the full dynamic range. The resulting intensity difference is proportional to $\sin(\theta)$. Unlike the $\phi$ calibration process, no $\theta_0$ correction is necessary. In practice, after the initial bar state calibration, we perform the $\phi$ phase shifter calibration once, and then the $\theta$ phase shifter calibration once, for every MZI sequentially. We estimate that the final calibration accuracy for each phase shifter is on the order of 0.1 rad.

\subsection*{Disclosures}
The authors declare that there are no financial interests, commercial affiliations, or other potential conflicts of interest that could have influenced the objectivity of this research or the writing of this paper.

\subsection* {Code, Data, and Materials Availability} 
 The data and code developed for this work is available from the corresponding author upon reasonable request.

\subsection* {Acknowledgments}
This work is an expanded version of Proc. SPIE 14150, Adaptive Optics Systems X, 141502J, originally presented at SPIE Astronomical Telescopes + Instrumentation 2026 in Copenhagen \cite{Lin:proc}. The original proceedings contained two minor errors. The horizontal axis for the original version of Figure \ref{fig:wfsint} in Ref. \citenum{Lin:proc} was mislabeled as phase and the reported sensitivity was overestimated by around 5\%. Both issues have been corrected here.
\\\\
This work was partly supported by cooperative agreement 80NSSC24M0197 between the NASA Ames Research Center and the SETI Institute. 
\\\\
This work was carried out at NASA Ames Research Center. Any opinions, findings, and conclusions or
recommendations expressed in this article are those of the authors and do not necessarily reflect the views of the National Aeronautics and Space Administration.


\bibliography{report}   
\bibliographystyle{spiejour}   


\vspace{2ex}\noindent\textbf{Jonathan Lin} is a postdoctoral researcher at NASA Ames Research Center. He received his BS degree from the University of California, Berkeley, in 2019, and his PhD degree from the University of California, Los Angeles, in 2025.

\listoffigures

\end{spacing}
\end{document}